\documentclass[aps,pra,reprint,amsmath,amssymb,superscriptaddress]{revtex4-2}

\usepackage{graphicx}
\usepackage{amsthm}
\usepackage{hyperref}

\newtheorem{lemma}{Lemma}
\newtheorem{theorem}{Theorem}
\newtheorem{corollary}{Corollary}
\newtheorem{proposition}{Proposition}

\newcommand{\FQ}{F_Q}
\newcommand{\fin}{\mathcal{F}}

\begin{document}

\title{Quantum limit on fringe narrowing in interferometry with photon-number-resolving detection}

\author{Christoph F. Wildfeuer}
\email{christoph.wildfeuer@fhnw.ch}
\affiliation{Institute for Sensors and Electronics, School of Engineering and Environment, University of Applied Sciences and Arts Northwestern Switzerland (FHNW), Klosterzelgstrasse 2, 5210 Windisch, Switzerland}

\date{\today}

\begin{abstract}
Photon-number-resolving, parity and on--off detection can make interference fringes much narrower than the classical fringe. This is called super-resolution. We ask how narrow a fringe can be and what the narrowing is good for. The width of any detection fringe is limited by the quantum Fisher information $\FQ$ of the probe. A fringe with full contrast has a full width at half maximum of at least $\pi/\sqrt{\FQ}$, which is a form of the Mandelstam--Tamm bound. We show that the narrowest full-contrast fringe of a pure probe is its fidelity fringe. N00N states reach $\pi/\sqrt{\FQ}$. Coherent light cannot reach it. Its optimum is $3.33/\sqrt{\FQ}$, and simple on--off detection attains this optimum for large photon numbers, so that no detector gives a narrower full-contrast fringe, however many photons it resolves. Number-resolved fringes of coherent light are $30\%$ narrower, at a reduced height. Rare, post-selected peaks can be narrower still, but only by a logarithmic factor for coherent light, and never narrower than the Heisenberg scale $\pi/N$ for $N$ photons. Photon loss caps the narrowing of any probe at a constant factor. For coherent light with squeezed vacuum, the parity of the photon number yields a full-contrast fringe that is narrower by the squeezing factor, which on--off detection cannot produce. Published experiments respect these limits, and coherent-state experiments with full-contrast outcomes operate at the optimum. Finally, the curvature of a perfect interference null equals the Fisher information for resolving two close phases, so the fringe limit is also the resolution limit. Photon-number resolution therefore improves resolution only where it raises the accessible Fisher information.
\end{abstract}

\maketitle

\section{Introduction}

An interferometer can be judged by two different figures of merit. Sensitivity is the smallest phase change that can be detected with a given number of photons. Resolution is the width of the narrowest feature in the detected signal. With classical light and intensity detection, the sensitivity is bounded by the shot-noise limit and the fringe width is fixed by the wavelength. Nonclassical probes can beat the shot-noise limit, which is called super-sensitivity~\cite{Caves1981,Giovannetti2004,Demkowicz2015}. Fringes narrower than the classical fringe are called super-resolution.

Super-resolution was first associated with entangled states. A N00N state of $N$ photons produces fringes that oscillate $N$ times faster than the classical fringe~\cite{Boto2000,Mitchell2004,Dowling2008}. It was later understood that entanglement is not needed for narrow fringes. Multiphoton detection of classical light also narrows the fringe~\cite{Resch2007}. Photon-number-resolving detection of a coherent state behind a Fabry--Perot interferometer gives number-resolved fringes that are narrower than the classical transmission peak~\cite{Wildfeuer2009}. Parity detection, on--off detection and binarised homodyne detection of coherent states give fringes whose width shrinks with the square root of the mean photon number, at shot-noise-limited sensitivity~\cite{Gao2010,Gerry2010,Distante2013,Cohen2014}. Squeezed light narrows them further~\cite{Schaefermeier2018}. Throughout this paper, super-resolution refers to the width of a peak and not to the period of the fringe.

These results leave three questions open. How narrow can a fringe be made by a clever choice of detection? What is a narrow fringe good for, if it does not improve the sensitivity? What does photon-number resolution add? This paper answers them with four results.

(i) The width of a fringe is bounded by the quantum Fisher information $\FQ$ of the probe. A full-contrast fringe has a full width at half maximum (FWHM) of at least $\pi/\sqrt{\FQ}$ (Sec.~\ref{sec:bound}). For a pure probe, the narrowest full-contrast fringe is the fidelity fringe. N00N states reach $\pi/\sqrt{\FQ}$. Coherent light cannot reach it, and on--off detection is already optimal for coherent light (Sec.~\ref{sec:saturation}).

(ii) Peaks below full contrast obey a second bound that is set by the spectral range of the phase generator. For $N$ photons it is $\pi/N$, with or without post-selection. For coherent light, a rare peak can be narrower only by a logarithmic factor (Sec.~\ref{sec:rare}).

(iii) Loss caps the narrowing of any probe at a constant factor beyond coherent light with on--off detection (Sec.~\ref{sec:loss}). For coherent light with squeezed vacuum, parity detection turns the squeezing into a narrower full-contrast fringe, which on--off detection cannot do. Loss lowers the height of this fringe before it widens it (Sec.~\ref{sec:squeezed}).

(iv) The curvature of a perfect null equals the Fisher information for the separation of two close, incoherent phases. The fringe bound is therefore also the limit of two-phase resolution, and a perfect null is the resource that reaches it (Sec.~\ref{sec:twophase}).

Section~\ref{sec:experiments} compares the limits with published experiments. Derivations of the quoted numbers are collected in the Appendix.

The first bound is not new. For pure probes it is the inequality of Mandelstam and Tamm~\cite{Mandelstam1945,Fleming1973}, which holds for every observable and not only for the survival probability. For mixed probes it expresses the monotonicity of the statistical distance of Wootters~\cite{Wootters1981} and of Braunstein and Caves~\cite{Braunstein1994}. Speed limits for mixed states and open systems are reviewed in Ref.~\cite{Deffner2017}; see also Ref.~\cite{Taddei2013}. Speed limits on observables of open systems and on measurement probabilities are given in Refs.~\cite{GarciaPintos2022,Budiyono2026}, and speed limits have been linked to the precision and scaling of quantum sensors~\cite{Maleki2023,Maleki2026}. The second bound is the Bernstein--Szeg\H{o} inequality for band-limited functions~\cite{Duffin1937,Borwein1995}. The two-phase result is the phase-domain counterpart of the quantum theory of two-source resolution~\cite{Tsang2016,Nair2016,Huang2021,Mazelanik2022}, and the condition under which the resolution survives was formulated in general by Gefen, Rotem and Retzker~\cite{Gefen2019}. What is added here is the application to fringe widths. To the author's knowledge, the optimal full-contrast fringe and the optimality of on--off detection, the band-limit bounds for rare peaks, the loss cap and the identity between fringe curvature and two-phase information have not been stated before.

\section{Setting}\label{sec:setting}

A probe state $\rho$ acquires a phase $\varphi$ and becomes $\rho_\varphi$. The family $\rho_\varphi$ has quantum Fisher information $\FQ(\varphi)$. For a unitary encoding $\rho_\varphi=e^{-i\varphi G}\rho\,e^{i\varphi G}$ with generator $G$, the quantum Fisher information does not depend on $\varphi$. It obeys $\FQ\le 4\,(\Delta G)^2$, with equality for pure states. Loss and noise are included in $\rho_\varphi$, which may be mixed.

Throughout the paper we consider a two-path interferometer with $G=J_z=(\hat n_a-\hat n_b)/2$, where $\hat n_a$ and $\hat n_b$ are the photon numbers in the two arms. A coherent state with mean photon number $\bar n$ that is split equally between the arms has $\FQ=\bar n$. The only exception is Sec.~\ref{sec:tails}. There we use a single mode with $G=\hat n$, whose phase is defined against an external reference, because the generator distribution of a coherent state is then simply its Poissonian photon-number distribution, with $\FQ=4\bar n$. All results are stated in units of $1/\sqrt{\FQ}$. In these units the results of Sec.~\ref{sec:tails} also hold for the two-path interferometer, as far as the generator distribution is Gaussian.

A detection outcome is described by an operator $E$ with $0\le E\le 1$. It can be any rule applied to the record of any measurement, for example ``no photon in the dark port'', ``an even number of photons'' or ``exactly $k$ photons''. The fringe of this outcome is its probability as a function of the phase,
\begin{equation}
p(\varphi)=\mathrm{Tr}\left[\rho_\varphi E\right].
\label{eq:fringe}
\end{equation}
A peak of height $P$ at $\varphi_0$ has a FWHM equal to the distance between the two nearest points on either side of $\varphi_0$ at which $p=P/2$. The half maximum is a convention. The bounds below hold at every level, and we quote the FWHM because it is the customary measure. We call the peak a full-contrast peak if $P=1$. We call $\varphi_0$ a perfect null of the outcome $E$ if $p(\varphi_0)=0$. A full-contrast peak of $E$ is a perfect null of the complementary outcome $1-E$.

\section{The fringe bound}\label{sec:bound}

\subsection{Bound for any outcome}

\begin{lemma}[Fringe bound]\label{lem:fringe}
Let $\rho_\varphi$ depend smoothly on $\varphi$. For any outcome $E$ and any two phases $\varphi_1<\varphi_2$,
\begin{equation}
\bigl|u(\varphi_2)-u(\varphi_1)\bigr|\le\frac12\int_{\varphi_1}^{\varphi_2}\!\sqrt{\FQ(\varphi)}\,d\varphi ,
\label{eq:thm1}
\end{equation}
where $u(\varphi)=\arcsin\sqrt{p(\varphi)}$.
\end{lemma}

\begin{proof}
Let $p_j=p(\varphi_j)$ and $\rho_j=\rho_{\varphi_j}$. Then
\begin{align}
\bigl|u(\varphi_2)-u(\varphi_1)\bigr|
&=\arccos\Bigl[\sqrt{p_1p_2}+\sqrt{(1-p_1)(1-p_2)}\Bigr]\nonumber\\
&\le\arccos\sqrt{F(\rho_1,\rho_2)}\nonumber\\
&\le\frac12\int_{\varphi_1}^{\varphi_2}\!\sqrt{\FQ(\varphi)}\,d\varphi .
\label{eq:chain}
\end{align}
The first line is an identity for two-outcome distributions. Its right-hand side is the statistical angle between the distributions $(p_1,1-p_1)$ and $(p_2,1-p_2)$ of the measurement $\{E,1-E\}$~\cite{Wootters1981}. The second line holds because no measurement distinguishes two states better than their fidelity $F(\rho_1,\rho_2)=\bigl(\mathrm{Tr}\sqrt{\sqrt{\rho_1}\rho_2\sqrt{\rho_1}}\bigr)^2$ allows~\cite{NielsenChuang}. The third line holds because the Bures angle $\arccos\sqrt F$ is the geodesic distance of the metric $ds^2=\FQ\,d\varphi^2/4$~\cite{Braunstein1994,Bengtsson2017}, and a geodesic is not longer than the path $\rho_\varphi$. The metric can differ from $\FQ/4$ at isolated phases where the rank of $\rho_\varphi$ changes~\cite{Safranek2017}. This does not affect the integral.
\end{proof}

The differential form of Lemma~\ref{lem:fringe} is
\begin{equation}
(p')^2\le \FQ(\varphi)\,p\,(1-p),
\label{eq:fisher}
\end{equation}
where the prime denotes the derivative with respect to $\varphi$. For $0<p<1$ it states that the classical Fisher information $(p')^2/[p(1-p)]$ of the two-outcome measurement cannot exceed $\FQ$~\cite{Braunstein1994}. For a pure probe and a unitary encoding, Eq.~(\ref{eq:fisher}) follows directly from the inequality of Mandelstam and Tamm, $|\partial_\varphi\langle A\rangle|\le2\,\Delta A\,\Delta G$~\cite{Mandelstam1945}, because the variance of an operator $0\le E\le1$ is at most $p(1-p)$.

The lemma states that $\arcsin\sqrt{p}$ cannot change faster than half the quantum Cram\'er--Rao rate. A fringe is therefore a slow function of the phase on the scale $1/\sqrt{\FQ}$. The lemma also covers joint outcomes of repeated probes. For $\nu$ independent repetitions and an outcome such as ``no click in $\nu$ shots'', $\FQ$ is replaced by $\nu\FQ$.

\begin{corollary}\label{cor:width}
Let $\FQ$ be constant. A peak of height $P$ has
\begin{equation}
\mathrm{FWHM}\ge\frac{4}{\sqrt{\FQ}}\left[\arcsin\sqrt{P}-\arcsin\sqrt{P/2}\right].
\label{eq:width}
\end{equation}
For a full-contrast peak this is $\mathrm{FWHM}\ge\pi/\sqrt{\FQ}$. For $P\ll1$ it is $\mathrm{FWHM}\ge1.17\sqrt{P}/\sqrt{\FQ}$.
\end{corollary}

\begin{proof}
Apply Lemma~\ref{lem:fringe} between the maximum and each of the two half-maximum points. For $P=1$ the bracket equals $\pi/2-\pi/4$. For small $P$ it tends to $(1-1/\sqrt2)\sqrt P$.
\end{proof}

If $\FQ$ depends on the phase, Eq.~(\ref{eq:width}) holds with $\FQ$ replaced by its maximum over the peak. For the projection onto the initial state of a pure probe, the full-contrast case is the half-life bound of Mandelstam and Tamm~\cite{Mandelstam1945,Fleming1973}.

\begin{corollary}\label{cor:signal}
Let $M$ be an observable with $-1\le M\le1$ and let $s(\varphi)=\mathrm{Tr}[\rho_\varphi M]$. Then
\begin{equation}
\frac{|s'|}{\sqrt{1-s^2}}\le\sqrt{\FQ(\varphi)} .
\label{eq:signal}
\end{equation}
If $\FQ$ is constant and $s$ falls from $1$ to $1/2$ on both sides of a maximum, its FWHM is at least $2\pi/(3\sqrt{\FQ})$.
\end{corollary}

\begin{proof}
The operator $E=(1+M)/2$ is a valid outcome with $p=(1+s)/2$. Inserting this into Eq.~(\ref{eq:fisher}) gives Eq.~(\ref{eq:signal}). Since $\arcsin\sqrt{(1+s)/2}=\pi/4+\tfrac12\arcsin s$, Lemma~\ref{lem:fringe} reads $|\arcsin s(\varphi_2)-\arcsin s(\varphi_1)|\le\int_{\varphi_1}^{\varphi_2}\sqrt{\FQ}\,d\varphi$. Between $s=1$ and $s=1/2$ the left-hand side is $\pi/2-\pi/6$ on each side of the maximum.
\end{proof}

Equation~(\ref{eq:signal}) is the error-propagation form of the quantum Cram\'er--Rao bound, $(\Delta M)^2/|s'|^2\ge1/\FQ$, combined with $(\Delta M)^2\le1-s^2$. Corollary~\ref{cor:signal} covers the parity signal. It does not cover unbounded signals such as a raw mean photon number.

Equality in Eq.~(\ref{eq:thm1}) requires that the two-outcome measurement saturates the quantum Cram\'er--Rao bound along the whole fringe. The fringe is then sinusoidal,
\begin{equation}
p(\varphi)=\cos^2\left[\tfrac12\sqrt{\FQ}\,(\varphi-\varphi_0)\right].
\label{eq:extremal}
\end{equation}

The bound has a direct operational reading. A full-contrast fringe is a one-sided test for the question whether the phase has moved away from $\varphi_0$. Its half width is the phase step that a single probe detects with probability one half.

\subsection{The narrowest full-contrast fringe}

Lemma~\ref{lem:fringe} does not say whether the limit $\pi/\sqrt{\FQ}$ can be reached with a given probe. For pure probes this question has a complete answer.

\begin{proposition}[Optimal full-contrast fringe]\label{prop:optimal}
Let the probe be pure, $\rho_\varphi=|\psi_\varphi\rangle\langle\psi_\varphi|$. If an outcome $E$ has $p(\varphi_0)=1$, then for all $\varphi$
\begin{equation}
p(\varphi)\ge\left|\langle\psi_{\varphi_0}|\psi_\varphi\rangle\right|^2 .
\label{eq:fidelity}
\end{equation}
Equality holds for $E=|\psi_{\varphi_0}\rangle\langle\psi_{\varphi_0}|$. If a signal of Corollary~\ref{cor:signal} has $s(\varphi_0)=1$, then $s(\varphi)\ge2\left|\langle\psi_{\varphi_0}|\psi_\varphi\rangle\right|^2-1$.
\end{proposition}

\begin{proof}
From $\langle\psi_{\varphi_0}|(1-E)|\psi_{\varphi_0}\rangle=0$ and $1-E\ge0$ it follows that $E|\psi_{\varphi_0}\rangle=|\psi_{\varphi_0}\rangle$. The operator $E$ therefore commutes with $\Pi_0=|\psi_{\varphi_0}\rangle\langle\psi_{\varphi_0}|$, and $E-\Pi_0=(1-\Pi_0)E(1-\Pi_0)\ge0$. Taking the expectation value in $|\psi_\varphi\rangle$ gives Eq.~(\ref{eq:fidelity}). The statement for $s$ follows with $E=(1+M)/2$.
\end{proof}

Proposition~\ref{prop:optimal} is close to a standard result of quantum hypothesis testing~\cite{Helstrom1976}: a test that never rejects the true state $|\psi_{\varphi_0}\rangle$ accepts an alternative $|\psi_\varphi\rangle$ with a probability of at least the overlap of the two states. What is new here is its reading as a statement about fringes.

The narrowest full-contrast fringe of a pure probe is thus its fidelity fringe, and the projection onto the initial state produces it. No other detection rule gives a narrower full-contrast fringe at any level, not only at half maximum. For a mixed probe the same argument gives $p(\varphi)\ge\mathrm{Tr}[\rho_\varphi\Pi_0]$, where $\Pi_0$ projects onto the support of $\rho_{\varphi_0}$.

Proposition~\ref{prop:optimal} also shows when the limit $\pi/\sqrt{\FQ}$ is reached. The extremal fringe of Eq.~(\ref{eq:extremal}) requires a sinusoidal fidelity. For a unitary encoding this means that the generator $G$ takes only two values in the probe state, with equal probabilities. To see this, note that the fidelity is the squared modulus of the characteristic function of the distribution of $G$ in the probe state. It is itself the characteristic function of the difference of two independent values of $G$. If it equals $\cos^2(\sqrt{\FQ}\,\delta/2)$ for small phase differences $\delta$, it does so for all $\delta$, because a characteristic function that is analytic at the origin is fixed by its values there~\cite{Lukacs1970}. The difference then takes the values $0$ and $\pm\sqrt{\FQ}$ with the probabilities $1/2$ and $1/4$, which is possible only for two equally likely values of $G$. All other pure probes have an optimal full-contrast fringe that is wider than $\pi/\sqrt{\FQ}$.

\section{Known schemes}\label{sec:saturation}

\begin{figure}[t]
\includegraphics[width=\columnwidth]{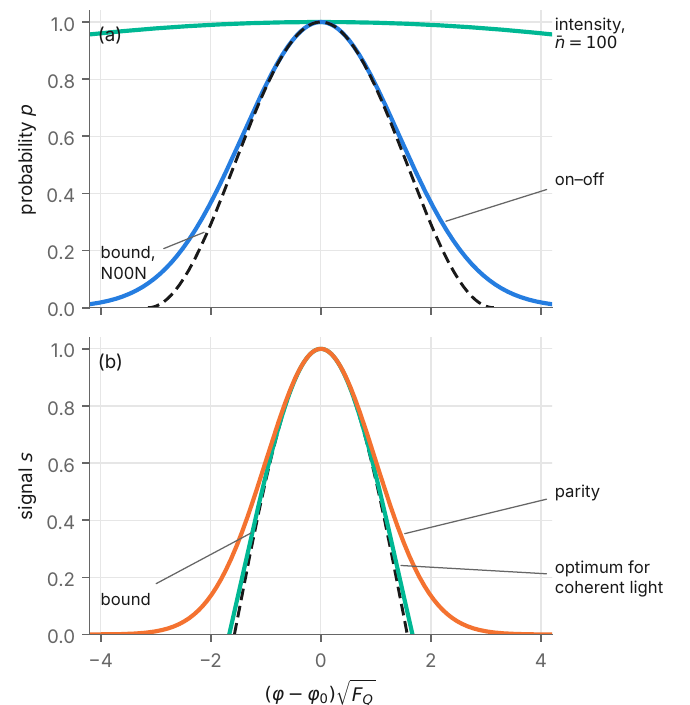}
\caption{Fringes on the scale $1/\sqrt{\FQ}$. (a) Probabilities of full-contrast outcomes. The dashed curve is the extremal fringe of Eq.~(\ref{eq:extremal}), which coincides with the N00N fringe. The on--off fringe of a coherent state is the optimal full-contrast fringe of coherent light. The intensity fringe is drawn for $\bar n=100$. (b) Bounded signals. The dashed curve is the extremal signal $\cos[\sqrt{\FQ}(\varphi-\varphi_0)]$ of Corollary~\ref{cor:signal}. The optimal signal of coherent light follows from Proposition~\ref{prop:optimal}. The parity signal is $10\%$ wider.\label{fig:fringes}}
\end{figure}

We now compare known super-resolving schemes with the bound and with the optimum. Table~\ref{tab:saturation} and Fig.~\ref{fig:fringes} summarise the results.

\textit{N00N state.} The state $(|N,0\rangle+|0,N\rangle)/\sqrt2$ has $\FQ=N^2$. The generator $J_z$ takes the two values $\pm N/2$ with equal probabilities. The probability of projecting the phase-shifted state onto the initial state is $p=\cos^2(N\varphi/2)$. This is the $N$-photon coincidence fringe~\cite{Mitchell2004}. Its FWHM is $\pi/N=\pi/\sqrt{\FQ}$. The N00N fringe saturates the bound exactly.

\textit{Coherent state with on--off detection.} A coherent state with mean photon number $\bar n$ enters one port of a two-path interferometer. It has $\FQ=\bar n$. The mean photon number at the dark output port is $\bar n\sin^2(\varphi/2)$, and the count is Poissonian. The probability of detecting no photon is
\begin{equation}
p_0(\varphi)=\exp\left[-\bar n\sin^2(\varphi/2)\right].
\label{eq:onoff}
\end{equation}
For $\bar n\gg1$ the fringe is the Gaussian $\exp(-\FQ\varphi^2/4)$ with a FWHM of $4\sqrt{\ln2}/\sqrt{\bar n}=3.33/\sqrt{\FQ}$. It has the same curvature at the peak as the extremal fringe of Eq.~(\ref{eq:extremal}), $1-p\simeq\FQ\varphi^2/4$, and differs from it only in shape. The ratio of the two widths at half maximum is the shape factor $4\sqrt{\ln2}/\pi=1.06$. This gap is not a deficit of the detector. The fidelity of the coherent probe is
\begin{equation}
\left|\langle\psi_{0}|\psi_\varphi\rangle\right|^2=\exp\left[-4\bar n\sin^2(\varphi/4)\right],
\label{eq:cohfid}
\end{equation}
which has the same FWHM of $3.33/\sqrt{\FQ}$ for $\bar n\gg1$. The widths of Eqs.~(\ref{eq:onoff}) and~(\ref{eq:cohfid}) differ by the factor $1+\ln2/(8\bar n)$, which is $0.9\%$ for $\bar n=10$ and $0.01\%$ for $\bar n=1000$ (Appendix). By Proposition~\ref{prop:optimal}, on--off detection is therefore asymptotically optimal. No detection rule, however many photons it resolves, gives a narrower full-contrast fringe of coherent light. The shape factor is a property of the probe. The fidelity is the squared modulus of the characteristic function of the generator distribution. A Gaussian distribution gives a Gaussian fringe, and only a distribution with two values gives the extremal fringe. The factor also depends on the level at which the width is taken. It is $1.01$ at $90\%$ of the maximum and $1.09$ at $1/e$, and it grows without limit towards the foot of the fringe, where the extremal fringe reaches zero and the Gaussian does not.

\textit{Coherent state with parity detection.} The parity of the dark-port photon number has the mean $s(\varphi)=\exp[-2\bar n\sin^2(\varphi/2)]$~\cite{Gao2010,Gerry2010}. Its FWHM is $4\sqrt{\ln2/2}/\sqrt{\bar n}=2.36/\sqrt{\FQ}$. Corollary~\ref{cor:signal} gives $2.09/\sqrt{\FQ}$, which a coherent probe cannot reach. By Proposition~\ref{prop:optimal}, the narrowest bounded signal of coherent light has a FWHM of $4\sqrt{\ln(4/3)}/\sqrt{\bar n}=2.15/\sqrt{\FQ}$. Parity detection is $10\%$ above this optimum.

\textit{Coherent state with number-resolved detection.} The outcome ``exactly $k$ photons at the dark port'' has the fringe $p_k=e^{-\mu}\mu^k/k!$ with $\mu=\bar n\sin^2(\varphi/2)$. It has two peaks per period, at $\mu=k$, with the height $e^{-k}k^k/k!\approx(2\pi k)^{-1/2}$. For $k\ll\bar n$ the FWHM of each peak is $2(\sqrt{\mu_+}-\sqrt{\mu_-})/\sqrt{\bar n}$, where $\mu_\pm$ are the two points at which $\mu^ke^{-\mu}$ has half its maximum. This gives $2.31/\sqrt{\FQ}$ for $k=1$ and tends to $2\sqrt{2\ln2}/\sqrt{\FQ}=2.36/\sqrt{\FQ}$ for large $k$. Number-resolved peaks are therefore $30\%$ narrower than the on--off fringe. Their height is $0.37$ for $k=1$ and $0.13$ for $k=10$, and their width does not shrink with $k$. They are peaks below full contrast and remain a factor of three to five above the limits for such peaks derived in Sec.~\ref{sec:rare}.

\textit{Intensity detection.} The normalised intensity fringe $\cos^2(\varphi/2)$ is the fringe of a single photon, for which $\FQ=1$. It has a FWHM of $\pi$ and saturates the single-photon bound. With $\bar n$ photons it is a factor $\sqrt{\bar n}$ wider than the limit. Super-resolution with coherent light closes exactly this gap. It can do so by a factor of at most $\sqrt{\FQ}$, which is $\sqrt{\bar n}$ for coherent light and $N$ for a N00N state. In this sense, resolution cannot outrun sensitivity.

\begin{table}[b]
\caption{Fringe widths of super-resolving schemes in units of $1/\sqrt{\FQ}$. ``Bound'' is the limit of Corollaries~\ref{cor:width} and~\ref{cor:signal}. ``Optimum'' is the narrowest fringe that Proposition~\ref{prop:optimal} allows for this probe.\label{tab:saturation}}
\begin{ruledtabular}
\begin{tabular}{lcccc}
Scheme & $\FQ$ & Width & Bound & Optimum\\
\hline
N00N state & $N^2$ & 3.14 & 3.14 & 3.14\\
Coherent, on--off & $\bar n$ & 3.33 & 3.14 & 3.33\\
Coherent, parity & $\bar n$ & 2.36 & 2.09 & 2.15\\
Single photon & 1 & 3.14 & 3.14 & 3.14\\
\end{tabular}
\end{ruledtabular}
\end{table}

\section{Peaks below full contrast}\label{sec:rare}

Corollary~\ref{cor:width} allows a peak of small height $P$ to be narrower by a factor $\sqrt P$. Such peaks occur whenever a rare outcome is selected, for example a high photon number in a number-resolved record. We now show that the $\sqrt P$ law is far too generous. The reason is that a fringe is a band-limited function.

\subsection{Band limit}

\begin{theorem}\label{thm:band}
Let $\rho_\varphi=e^{-i\varphi G}\rho\,e^{i\varphi G}$, and let $\rho$ be supported on eigenvalues of $G$ within an interval of length $\Omega$. Let $P=\sup_\varphi p(\varphi)$ for an outcome $E$. Then, for all $\varphi$,
\begin{equation}
(p')^2\le\Omega^2\,p\,(P-p),
\label{eq:szego}
\end{equation}
and the FWHM of a peak of height $P$ is at least $\pi/\Omega$.
\end{theorem}

\begin{proof}
In the eigenbasis of $G$ with eigenvalues $g_j$, the fringe is $p(\varphi)=\sum_{j,l}\rho_{jl}E_{lj}\,e^{-i(g_j-g_l)\varphi}$. All frequencies lie in $[-\Omega,\Omega]$. The function $f=(2p-P)/P$ is real, band-limited to $\Omega$ and bounded by $1$ in modulus. The Bernstein--Szeg\H{o} inequality, in the form of Duffin and Schaeffer for functions of exponential type~\cite{Duffin1937,Borwein1995}, states that $(f')^2+\Omega^2f^2\le\Omega^2$. This is Eq.~(\ref{eq:szego}). It implies that $\arcsin\sqrt{p/P}$ changes at a rate of at most $\Omega/2$. The points at which $p$ equals $0$ or $P$ are isolated, because $p$ is an entire function of $\varphi$, so the rate bound holds across them. Between the maximum and a half-maximum point $\arcsin\sqrt{p/P}$ changes by $\pi/4$.
\end{proof}

The result does not depend on the height of the peak. It holds for mixed probes and for any loss that acts after the phase shift, because such loss only changes the operator $E$. Only those coherences $\rho_{jl}$ contribute for which $E_{lj}\neq0$. If the outcome acts within a spectral window of $G$ only, $\Omega$ can therefore be replaced by the length of this window. Since $\FQ\le\Omega^2$, Theorem~\ref{thm:band} is weaker than Corollary~\ref{cor:width} at full contrast. It takes over for small $P$.

\begin{corollary}\label{cor:heisenberg}
For a probe with at most $N$ photons in a two-path interferometer, every outcome has $\mathrm{FWHM}\ge\pi/N$ at its highest peak.
\end{corollary}

\begin{proof}
The eigenvalues of $J_z$ on states with at most $N$ photons lie between $-N/2$ and $N/2$, so that $\Omega=N$.
\end{proof}

Post-selection therefore cannot produce a main peak that is narrower than the N00N fringe.

\subsection{Probes without a sharp spectral range}\label{sec:tails}

A coherent state has no finite $\Omega$. Its generator distribution has thin tails, however, and the tails can be cut off at a small cost.

\begin{proposition}\label{prop:tail}
Let the probe be pure, $\rho=|\psi\rangle\langle\psi|$. Let $\Pi_W$ project onto the eigenvalues of $G$ in a window of length $\Omega_W$, and let $\delta=1-\langle\psi|\Pi_W|\psi\rangle$ be the weight outside the window. If $2\sqrt\delta<(1-1/\sqrt2)\sqrt P$, a peak of height $P=\sup_\varphi p$ has
\begin{align}
\mathrm{FWHM}\ge\frac{4}{\Omega_W}\biggl[&\arcsin\frac{\sqrt P-\sqrt\delta}{\sqrt P+\sqrt\delta}\nonumber\\
&-\arcsin\frac{\sqrt{P/2}+\sqrt\delta}{\sqrt P+\sqrt\delta}\biggr].
\label{eq:tail}
\end{align}
\end{proposition}

\begin{proof}
Write $p=\|A\|^2$ with $A(\varphi)=E^{1/2}e^{-i\varphi G}|\psi\rangle$, and let $A_W(\varphi)=E^{1/2}e^{-i\varphi G}\Pi_W|\psi\rangle$. Then $\|A-A_W\|\le\sqrt\delta$ for all $\varphi$. The function $q=\|A_W\|^2$ is band-limited to $\Omega_W$. Its supremum $Q$ obeys $\sqrt Q\le\sqrt P+\sqrt\delta$. At the maximum of $p$ one has $\sqrt q\ge\sqrt P-\sqrt\delta$, and at the half-maximum points $\sqrt q\le\sqrt{P/2}+\sqrt\delta$. Equation~(\ref{eq:szego}) is homogeneous in $p$, so Theorem~\ref{thm:band} applies to $q$ although $\Pi_W|\psi\rangle$ is not normalised. It bounds the rate of change of $\arcsin\sqrt{q/Q}$ by $\Omega_W/2$. The difference of the two arcsines is smallest for the largest admissible $Q$, which gives Eq.~(\ref{eq:tail}).
\end{proof}

For $\delta\ll P$ the bracket tends to $\pi/4$ and the bound becomes $\pi/\Omega_W$. The window can be chosen freely, so the best bound follows from an optimisation over $\Omega_W$. For a Gaussian generator distribution with standard deviation $\sigma=\sqrt{\FQ}/2$, a window of $\pm m\sigma$ has $\Omega_W=m\sqrt{\FQ}$ and $\delta\approx e^{-m^2/2}$. The condition of Proposition~\ref{prop:tail} requires $m^2>2\ln(1/P)+c$ with a constant $c\approx8$, and a bracket close to $\pi/4$ requires a somewhat larger constant. For $P\to0$ the bound therefore scales as
\begin{equation}
\mathrm{FWHM}\times\sqrt{\FQ}\sim\frac{\pi}{\sqrt{2\ln(1/P)}} ,
\label{eq:log}
\end{equation}
where $\sim$ means that the ratio of the two sides tends to one (Appendix). A rare peak of coherent light can thus be narrower than a full-contrast peak only by a logarithmic factor. Equation~(\ref{eq:log}) is a scaling law and not a bound at finite $P$. The constant $c$ is not small compared with $2\ln(1/P)$ for any realistic peak height, and the Gaussian form of the tails requires $\ln(1/P)\ll\bar n$.

\begin{figure}[t]
\includegraphics[width=\columnwidth]{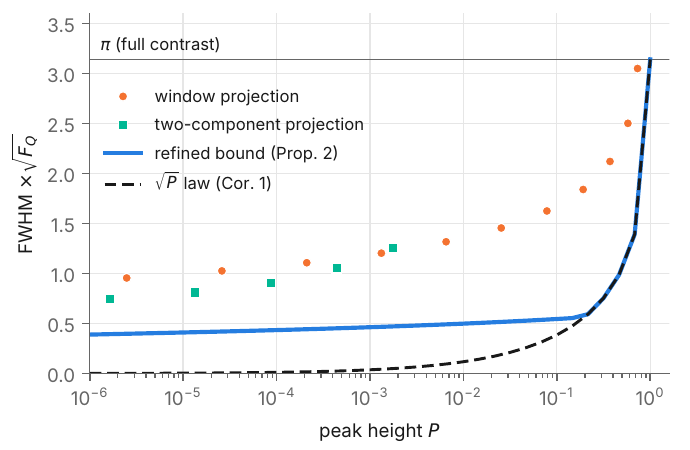}
\caption{Width of a peak of height $P$ for a Poissonian probe ($\bar n=400$). Dashed: the $\sqrt P$ law of Corollary~\ref{cor:width}. Solid: the bound of Proposition~\ref{prop:tail}, optimised over the window. Symbols: the two explicit constructions described in the text. The horizontal line marks the full-contrast limit $\pi$.\label{fig:rare}}
\end{figure}

The bound itself is given in Table~\ref{tab:rare} and Fig.~\ref{fig:rare} for a coherent state with $\bar n=400$ and generator $\hat n$. The results in units of $1/\sqrt{\FQ}$ depend only weakly on $\bar n$. At $P=10^{-2}$ the bound is $0.50$, where the $\sqrt P$ law would allow $0.12$. At $P=10^{-6}$ it is $0.39$ against $0.001$.

\begin{table}[b]
\caption{Lower bounds on $\mathrm{FWHM}\times\sqrt{\FQ}$ for a peak of height $P$ of a Poissonian probe ($\bar n=400$). ``Window'' and ``Two comp.'' are the widths of the window projection and of the two-component projection described in the text. They are evaluated at the available peak height nearest to $P$.\label{tab:rare}}
\begin{ruledtabular}
\begin{tabular}{ccccc}
$P$ & $\sqrt P$ law & Prop.~\ref{prop:tail} & Window & Two comp.\\
\hline
$10^{-1}$ & 0.385 & 0.545 & 1.73 & ---\\
$10^{-2}$ & 0.118 & 0.499 & 1.38 & 1.80\\
$10^{-3}$ & 0.037 & 0.463 & 1.20 & 1.14\\
$10^{-4}$ & 0.012 & 0.434 & 1.07 & 0.91\\
$10^{-6}$ & 0.001 & 0.389 & 0.92 & 0.75\\
\end{tabular}
\end{ruledtabular}
\end{table}

The logarithmic law can be reached. We give two explicit outcomes of the form $E=|\chi\rangle\langle\chi|$. In the first, $\chi$ has amplitudes proportional to $1/\psi_k$ on a window of the photon-number distribution, where $\psi_k$ are the amplitudes of the probe. The fringe is then a Dirichlet kernel. In the second, $\chi$ is a superposition of two number states at equal distance $h$ from the mean. The fringe is sinusoidal with a FWHM of $\pi/(2h)$. This equals the bound of Theorem~\ref{thm:band} for the window between the two components, which has the length $2h$. With the Gaussian form of the amplitudes (Appendix), the peak height is $P\approx2(2\pi\bar n)^{-1/2}e^{-h^2/(2\bar n)}$ and
\begin{equation}
\mathrm{FWHM}\times\sqrt{\FQ}\approx\frac{\pi}{\sqrt{2\ln(1/P)-\ln(\pi\bar n/2)}} .
\label{eq:twocomp}
\end{equation}
For $\bar n=10^4$ this estimate agrees with the exact widths within $1\%$. They are $1.54$, $0.74$ and $0.56$ at $P=10^{-3}$, $10^{-6}$ and $10^{-9}$.

Two conclusions follow. First, the scaling law of Eq.~(\ref{eq:log}) is attained with the constant $\pi$ in the regime $\ln(\pi\bar n)\ll\ln(1/P)\ll\bar n$. The law is tight there. Second, at moderate peak heights the constructions stay above the bound by a factor that depends on $\bar n$. It is about two for $\bar n=400$ and $P\approx10^{-6}$ (Table~\ref{tab:rare}), and about three for $\bar n=10^4$ and $P=10^{-3}$.

Both outcomes are abstract projections. No simple optical measurement is known that realises them. The number-resolved peaks of Sec.~\ref{sec:saturation} stay well above the bound. The limits of this section are therefore not approached by photon counting with coherent light.

\subsection{Secondary peaks}

Theorem~\ref{thm:band} refers to the highest peak of an outcome. A secondary peak of height $P_1<P$ obeys the weaker bound
\begin{equation}
\mathrm{FWHM}\ge\frac{4}{\Omega}\left[\arcsin\sqrt{\frac{P_1}{P}}-\arcsin\sqrt{\frac{P_1}{2P}}\right],
\label{eq:secondary}
\end{equation}
which is $1.17\sqrt{P_1/P}/\Omega$ for $P_1\ll P$. Such features are superoscillations. A band-limited function can oscillate locally faster than its highest frequency, at the price of a small amplitude~\cite{Berry2006,Eliezer2017}. Equation~(\ref{eq:secondary}) quantifies the price for fringes: for $r\gg1$, a secondary peak that is $r$ times narrower than $\pi/\Omega$ is lower than the main peak by a factor of at least $r^2/7.2$.

\section{Loss}\label{sec:loss}

Lemma~\ref{lem:fringe} holds for mixed states. Loss therefore enters only through $\FQ$.

A coherent state that suffers a transmission $\eta$ remains a coherent state with $\bar n$ replaced by $\eta\bar n$. Its on--off fringe has a FWHM of $3.33/\sqrt{\eta\bar n}$ and remains optimal. A N00N state with transmission $\eta$ in each arm has $\FQ=\eta^NN^2$~\cite{Dorner2009,Demkowicz2015}. Its coincidence fringe keeps the width $\pi/N$, but its height falls to $P=\eta^N$. It becomes a rare peak. Corollary~\ref{cor:width} then gives a bound between $1.17/N$ and $\pi/N$, because the factor $\sqrt P$ cancels against $\sqrt{\FQ}$. Corollary~\ref{cor:heisenberg} gives $\pi/N$ and is saturated.

Consider now any probe with mean photon number $\bar n$ in the two arms and no additional phase reference, and a transmission $\eta$ in both arms. The second condition means that the phase is defined between the two arms only, so that superpositions of different total photon numbers carry no phase information. The phase uncertainty obeys $\Delta\varphi\ge\sqrt{(1-\eta)/(\eta\bar n)}$~\cite{Escher2011,Demkowicz2012,Demkowicz2015}. This is equivalent to $\FQ\le\eta\bar n/(1-\eta)$. Lemma~\ref{lem:fringe} turns it into a cap on fringe narrowing,
\begin{equation}
\mathrm{FWHM}\ge\pi\sqrt{\frac{1-\eta}{\eta\,\bar n}}
\label{eq:losscap}
\end{equation}
for every full-contrast fringe. Compared with coherent light and on--off detection at the same $\eta$ and $\bar n$, no state and no detector can narrow a full-contrast fringe by more than a factor $1.06/\sqrt{1-\eta}$. Table~\ref{tab:loss} lists this factor. At $90\%$ transmission it is $3.4$. At $50\%$ it is $1.5$.

The cap is an upper limit. It is not known whether a lossy probe can attain it with a full-contrast fringe. For small loss it is superseded by Corollary~\ref{cor:heisenberg}, which limits the narrowing with $N$ photons to a factor $1.06\sqrt{N/\eta}$. The smaller of the two factors applies. The squeezed probe of Sec.~\ref{sec:squeezed} shows what happens in a concrete case: loss removes the full contrast of the fringe, and the narrowing stays below the cap.

\begin{table}[b]
\caption{Largest possible narrowing of a full-contrast fringe relative to coherent light with on--off detection, for a transmission $\eta$ in both arms.\label{tab:loss}}
\begin{ruledtabular}
\begin{tabular}{lcccccc}
$\eta$ & 0.99 & 0.95 & 0.90 & 0.80 & 0.70 & 0.50\\
\hline
$1.06/\sqrt{1-\eta}$ & 10.6 & 4.7 & 3.4 & 2.4 & 1.9 & 1.5\\
\end{tabular}
\end{ruledtabular}
\end{table}

\section{Squeezed light with number-resolving detection}\label{sec:squeezed}

For coherent light, number resolution does not narrow a full-contrast fringe. We now treat a probe for which it does. A coherent state with $\bar n_c$ photons and a squeezed vacuum with squeezing parameter $r$ enter the two input ports of the interferometer~\cite{Caves1981}. The squeezed quadrature is aligned with the coherent amplitude. The probe has $\bar n=\bar n_c+\sinh^2r$ photons and~\cite{Pezze2008}
\begin{equation}
\FQ=\bar n_c\,e^{2r}+\sinh^2r .
\label{eq:sqfq}
\end{equation}

\subsection{Parity and on--off detection}

The dark output port is in a Gaussian state. With $C=\cos^2(\varphi/2)$ and $S=\sin^2(\varphi/2)$, the mean of the photon-number parity at this port is (Appendix)
\begin{equation}
s(\varphi)=\frac{1}{\sqrt{1+\sin^2\!\varphi\,\sinh^2r}}\,\exp\left[-\frac{2\bar n_cS}{Ce^{-2r}+S}\right].
\label{eq:sqparity}
\end{equation}
Parity detection is known to reach the quantum Cram\'er--Rao bound of this probe~\cite{Seshadreesan2011}. Three properties of Eq.~(\ref{eq:sqparity}) matter here.

First, $s(0)=1$. A squeezed vacuum contains only even photon numbers. The outcome ``even number of photons at the dark port'' is therefore certain at $\varphi=0$, and its fringe has full contrast.

Second, for $\bar n_c\gg\sinh^2r$ the signal is $s\simeq\exp(-\FQ\varphi^2/2)$. Its FWHM is $2.36/\sqrt{\FQ}$, the same value as for coherent light in units of $1/\sqrt{\FQ}$. At equal photon number the fringe is narrower than the parity fringe of coherent light by the factor $\sqrt{\FQ/\bar n}\approx e^{r}$, which is $3.2$ for $10$~dB of squeezing. The optimum of Proposition~\ref{prop:optimal} can be evaluated for this probe as well. Its fidelity fringe has a FWHM of $3.33/\sqrt{\FQ}$, and its narrowest bounded signal has $2.15/\sqrt{\FQ}$. Parity detection is again $10\%$ above the optimum.

\begin{figure*}[t]
\includegraphics[width=0.8\textwidth]{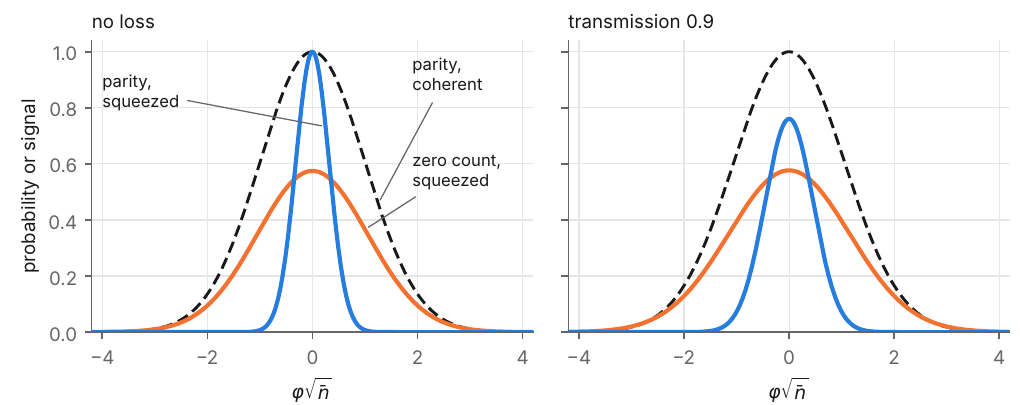}
\caption{Coherent light with $10$~dB of squeezed vacuum ($\bar n_c=400$). Parity signal of Eq.~(\ref{eq:sqparity}) and zero-count probability of Eq.~(\ref{eq:sqzero}), without loss and with a transmission of $0.9$. The dashed curve is the parity signal of coherent light with the same photon number. Loss lowers the parity peak to $0.76$ and widens it.\label{fig:squeezed}}
\end{figure*}

Third, on--off detection cannot use the squeezing. The probability of detecting no photon at the dark port is
\begin{equation}
p_0(\varphi)=\frac{2}{\sqrt{v_-v_+}}\exp\left[-\frac{2\bar n_cS}{v_-}\right],\quad v_\pm=Ce^{\pm2r}+S+1 .
\label{eq:sqzero}
\end{equation}
Its peak height is $1/\cosh r$, because the squeezed vacuum itself contains photons. Its FWHM is $2.89$, $2.64$ and $2.48$ in units of $1/\sqrt{\bar n}$ for $3$, $6$ and $10$~dB, against $3.33$ for coherent light, and it cannot fall below $2.36/\sqrt{\bar n}$ for any squeezing. On--off detection thus gains at most a factor $\sqrt2$, at a peak height of $0.58$ for $10$~dB. The parity, which requires number resolution, gains the full factor $e^{r}$ at full contrast (Fig.~\ref{fig:squeezed}). This is the sense in which photon-number resolution improves resolution where it raises the accessible Fisher information.

\subsection{Loss}

A transmission $\eta$ in both arms acts on the output state. The parity signal becomes
\begin{equation}
s_\eta(\varphi)=\frac{1}{\sqrt{w_-w_+}}\exp\left[-\frac{2\eta\bar n_cS}{w_-}\right],
\label{eq:sqloss}
\end{equation}
with $w_\pm=\eta\,(Ce^{\pm2r}+S)+1-\eta$. Two effects appear. The peak is no longer a full-contrast peak. Its height is
\begin{equation}
s_\eta(0)=\frac{1}{\sqrt{1+4\eta(1-\eta)\sinh^2r}} ,
\label{eq:sqpeak}
\end{equation}
because each lost photon flips the parity. The width is $2.36/\sqrt{\FQ^{(\eta)}}$ with
\begin{equation}
\FQ^{(\eta)}\simeq\frac{\eta\,\bar n_c}{1-\eta+\eta\,e^{-2r}}\le\frac{\eta\,\bar n}{1-\eta}
\label{eq:sqfqloss}
\end{equation}
for $\bar n_c\gg\sinh^2r$. This is the quantum Fisher information of the lossy probe in this regime (Appendix). The same probe is close to optimal for phase estimation under loss~\cite{Demkowicz2013}. Relative to the parity fringe of coherent light with the same $\eta$ and $\bar n$, the narrowing is $(1-\eta+\eta e^{-2r})^{-1/2}$. It stays below $1/\sqrt{1-\eta}$ for any squeezing, in agreement with Sec.~\ref{sec:loss}. Table~\ref{tab:sqloss} lists the values for $10$~dB.

Loss therefore costs height before it costs width. With $10$~dB of squeezing and $\eta=0.9$ the fringe is still $2.3$ times narrower than for coherent light, but the peak of the parity signal has fallen to $0.76$. A nonclassical probe under loss has no full-contrast fringe in this example, and the cap of Eq.~(\ref{eq:losscap}) is not reached.

\begin{table}[b]
\caption{Parity fringe of coherent light with $10$~dB of squeezed vacuum under loss ($\bar n_c=400$). Peak height of Eq.~(\ref{eq:sqpeak}), narrowing relative to the parity fringe of coherent light with the same transmission and photon number, and the cap $1/\sqrt{1-\eta}$.\label{tab:sqloss}}
\begin{ruledtabular}
\begin{tabular}{lccccc}
$\eta$ & 1 & 0.95 & 0.90 & 0.80 & 0.50\\
\hline
Peak height & 1 & 0.85 & 0.76 & 0.66 & 0.58\\
Narrowing & 3.16 & 2.63 & 2.29 & 1.89 & 1.35\\
Cap & --- & 4.47 & 3.16 & 2.24 & 1.41\\
\end{tabular}
\end{ruledtabular}
\end{table}

\section{Two-phase resolution}\label{sec:twophase}

We now give the narrow fringe an operational meaning. It follows Rayleigh's criterion, for which resolution is the ability to tell two close values apart. Two phases $\varphi_0\pm\varepsilon/2$ occur with equal weight and without mutual coherence, and the task is to estimate their separation $\varepsilon$. Two physical situations must be distinguished.

In the first situation the phase jumps from shot to shot. An example is a target that switches between two ranges. All photons of one probe see the same phase, and the state of the probe is the mixture
\begin{equation}
\bar\rho_\varepsilon=\tfrac12\left(\rho_{\varphi_0+\varepsilon/2}+\rho_{\varphi_0-\varepsilon/2}\right).
\label{eq:mixture}
\end{equation}

In the second situation both phases are present at the same time. An example is a pair of spectral lines in an interferometer with a fixed path difference. Each photon then sees one of the two phases. Equation~(\ref{eq:mixture}) applies to the single photon, and the information of independent photons adds. For coherent light, the counts are Poissonian with the average of the two mean values, and the information is $\bar n$ times the single-photon value.

The two situations agree for coherent light at an interference null, because both phases then give the same count statistics. They differ away from the null, as shown below.

An outcome $E$ has the probability $\bar p(\varepsilon)=\tfrac12[p(\varphi_0+\varepsilon/2)+p(\varphi_0-\varepsilon/2)]$ in the state $\bar\rho_\varepsilon$ and contributes the Fisher information $I_E(\varepsilon)=(\partial_\varepsilon\bar p)^2/[\bar p(1-\bar p)]$.

\begin{theorem}\label{thm:twophase}
(i) The quantum Fisher information of $\bar\rho_\varepsilon$ with respect to $\varepsilon$ is at most $\FQ/4$, where $\FQ$ is the larger of $\FQ(\varphi_0\pm\varepsilon/2)$.

(ii) If $0<p(\varphi_0)<1$, then
\begin{equation}
I_E(\varepsilon)=\frac{\varepsilon^2\,p''(\varphi_0)^2}{16\,p(\varphi_0)\,[1-p(\varphi_0)]}+O(\varepsilon^4).
\label{eq:curse}
\end{equation}

(iii) If the fringe has a perfect null or a full-contrast peak at $\varphi_0$ with curvature $\kappa=|p''(\varphi_0)|/2$, then
\begin{equation}
\lim_{\varepsilon\to0}I_E(\varepsilon)=\kappa\le\frac{\FQ(\varphi_0)}{4}.
\label{eq:curvature}
\end{equation}
\end{theorem}

\begin{proof}
(i) The quantum Fisher information is convex~\cite{Toth2014}. Each of the two components depends on $\varepsilon$ through a phase $\pm\varepsilon/2$ and has the quantum Fisher information $\FQ(\varphi_0\pm\varepsilon/2)/4$. (ii) and (iii) A Taylor expansion gives $\bar p(\varepsilon)=p(\varphi_0)+\varepsilon^2p''(\varphi_0)/8+O(\varepsilon^4)$ and $\partial_\varepsilon\bar p=\varepsilon\,p''(\varphi_0)/4+O(\varepsilon^3)$. If $p(\varphi_0)$ is neither $0$ nor $1$, the denominator of $I_E$ stays finite and (ii) follows. At a perfect null, $p\simeq\kappa(\varphi-\varphi_0)^2$, so that $\bar p\simeq\kappa\varepsilon^2/4$ and $\partial_\varepsilon\bar p\simeq\kappa\varepsilon/2$, which gives $I_E\to\kappa$. A full-contrast peak is treated in the same way with $1-\bar p$ in place of $\bar p$. Finally, Lemma~\ref{lem:fringe} applied near the null gives $\sqrt\kappa\,|\varphi-\varphi_0|\le\tfrac12\sqrt{\FQ}\,|\varphi-\varphi_0|$, hence $\kappa\le \FQ/4$.
\end{proof}

Part (ii) is Rayleigh's curse~\cite{Tsang2016}: the information about the separation vanishes quadratically for an ordinary fringe. Part (iii) shows that a perfect extremum lifts the curse. This is an instance of the general criterion of Ref.~\cite{Gefen2019}, according to which the resolution survives if the noise of the measurement vanishes together with the signal. Theorem~\ref{thm:twophase} adds the value of the surviving information. It is the curvature of the fringe. The limit $\FQ/4$ appears twice, once as the quantum limit of the estimation problem and once as the second-order form of the fringe bound. The limit of fringe narrowing and the limit of two-phase resolution are the same statement.

All schemes of Sec.~\ref{sec:saturation} reach the limit. The N00N fringe has $\kappa=N^2/4$. The on--off fringe of Eq.~(\ref{eq:onoff}) and the even-count probability of parity detection both have $\kappa=\bar n/4$. The even-count probability of the squeezed probe of Sec.~\ref{sec:squeezed} has $\kappa=\FQ/4$ with the larger $\FQ$ of Eq.~(\ref{eq:sqfq}). Plain photon counting at the dark port reaches the limit as well. We write $I_\varepsilon$ for the Fisher information of a complete count record, in contrast to $I_E$ for a single outcome. For a coherent state the two phases give the same Poissonian count with mean $\bar n\sin^2(\varepsilon/4)$, and
\begin{equation}
I_\varepsilon=\frac{\bar n}{4}\cos^2(\varepsilon/4)
\label{eq:darkport}
\end{equation}
in both situations. The resource is thus the null and not the narrowing. Number resolution adds nothing to this task for coherent light. The null plays the role that mode sorting and image inversion play in imaging~\cite{Tsang2016,Nair2016} and that mode-selective detection plays in the time and frequency domain~\cite{Huang2021,Mazelanik2022}.

\textit{Imperfect nulls.} A background of $b$ counts per shot at the dark port restores the curse. With a fringe visibility $V$ and a mean number $d$ of dark counts per shot, the background is $b=\bar n(1-V)/2+d$, and for small $\varepsilon$
\begin{equation}
I_\varepsilon\simeq\frac{V\bar n}{4}\,\frac{\varepsilon^2}{\varepsilon^2+\varepsilon_c^2},\qquad\varepsilon_c=4\sqrt{\frac{b}{V\bar n}} .
\label{eq:crossover}
\end{equation}
Without dark counts, $\varepsilon_c=\sqrt{8(1-V)/V}$ does not depend on $\bar n$. A visibility of $99\%$ gives $\varepsilon_c=0.28$~rad.

\begin{figure}[t]
\includegraphics[width=\columnwidth]{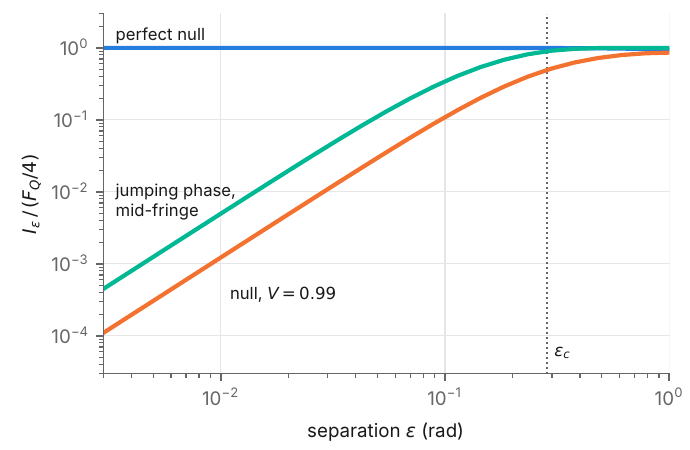}
\caption{Fisher information for the separation $\varepsilon$ of two incoherent phases, in units of $\FQ/4$, for a coherent state with $\bar n=100$. Photon counting at a perfect null stays at the quantum limit. A null with visibility $V=0.99$ loses the information below the crossover $\varepsilon_c$ of Eq.~(\ref{eq:crossover}). For a phase that jumps from shot to shot, counting both ports at mid-fringe suffers Rayleigh's curse below the shot-noise scale. For two simultaneous lines the information at mid-fringe is zero [Eq.~(\ref{eq:twolines})].\label{fig:twophase}}
\end{figure}

\textit{Operation away from the null.} Here the two situations differ. For a jumping phase at mid-fringe, the information is $I_\varepsilon\simeq\bar n^2\varepsilon^2/8$ for $\varepsilon\ll1/\sqrt{\bar n}$, even if both output ports are counted. It stems from the excess variance of the count difference. Intensity detection then resolves the two phases only when their separation exceeds the shot-noise uncertainty of a single shot. For two simultaneous lines, the counts at the two ports are Poissonian with the means $(\bar n/2)[1\pm\cos\varphi_0\cos(\varepsilon/2)]$, and
\begin{equation}
I_\varepsilon=\frac{\bar n}{4}\,\frac{\cos^2\!\varphi_0\,\sin^2(\varepsilon/2)}{1-\cos^2\!\varphi_0\,\cos^2(\varepsilon/2)} .
\label{eq:twolines}
\end{equation}
This equals $\bar n/4$ at the null $\varphi_0=0$. Away from the null it falls as $(\bar n/16)\,\varepsilon^2\cot^2\!\varphi_0$ for small $\varepsilon$, and it vanishes at mid-fringe for every separation. Figure~\ref{fig:twophase} compares the perfect null, the imperfect null and the jumping phase at mid-fringe.

\textit{Unknown mean phase.} Equation~(\ref{eq:twolines}) also states how well the mean phase must be known. For small $\varepsilon$ and an offset $\varphi_0$ from the null it reads $I_\varepsilon\simeq(\bar n/4)\,\varepsilon^2/(\varepsilon^2+4\tan^2\!\varphi_0)$. An offset acts like a background, and the information is lost for separations below $2|\tan\varphi_0|$. The null must therefore be held more precisely than half the separation that is to be resolved. If the mean phase is not known in advance, it has to be estimated together with the separation, like the centroid in two-source imaging~\cite{Tsang2016}. For a jumping phase the task is the estimation of the amplitude of a phase noise. The joint estimation of a phase and the amplitude of Gaussian phase diffusion has been analysed for single photons, coherent states and N00N states~\cite{Vidrighin2014}. Theorem~\ref{thm:twophase} treats the binary counterpart and adds the link to the fringe.

\textit{Fabry--Perot interferometer.} A lossless cavity with coefficient of finesse $\fin$ transmits the fraction $\tau(\theta)=1/(1+\fin\sin^2\theta)$ of the light, where $\theta$ is the single-pass phase. For two lines at $\pm\varepsilon/2$ from resonance, the reflected port is the dark port. Counting the reflected photons gives $I_\varepsilon\to\bar n\fin$. Counting the transmitted photons gives $I_\varepsilon\simeq\bar n\fin^2\varepsilon^2/4$, which vanishes for small separations. For a mirror reflectivity of $0.91$ and $\varepsilon=0.005$, the reflected port carries $99\%$ of $\bar n\fin$ and the transmitted port $0.3\%$. Without an external phase reference, the output of the cavity has $\FQ=4\bar n\fin$ at resonance, so that reflected-port counting attains the limit $\FQ/4$ of Theorem~\ref{thm:twophase}. A phase reference would raise $\FQ$ to $\bar n(8\fin+4)$ (Appendix).

\section{Comparison with experiments}\label{sec:experiments}

Table~\ref{tab:experiments} compares published experiments with the limits. All widths are converted to a FWHM in units of $1/\sqrt{\FQ}$. The conversions were made for this comparison and are explained below.

\begin{table*}[t]
\caption{Published experiments against the limits. ``Width'' is the FWHM in units of $1/\sqrt{\FQ}$, converted from the reported value as described in the text. ``Bound'' is Corollary~\ref{cor:width} for a probability of peak height $P$, or Corollary~\ref{cor:signal} for the parity signal. ``Optimum'' is Proposition~\ref{prop:optimal} for a coherent probe.\label{tab:experiments}}
\begin{ruledtabular}
\begin{tabular}{lllcllcc}
Ref. & Probe, $\bar n$ & Outcome & $P$ & Reported & Width & Bound & Optimum\\
\hline
\cite{Cohen2014} & Coherent, $4150(150)$ & Parity signal & 1 & $\lambda/288$ & $2.34(4)$ & 2.09 & 2.15\\
\cite{Cohen2014} & Coherent, $4150(150)$ & Zero count & 1 & $\lambda/202(2)$ & $3.34(7)$ & 3.14 & 3.33\\
\cite{Cohen2014} & Coherent, $200(8)$ & Zero count & 1 & $\lambda/45(1)$ & $3.29(10)$ & 3.14 & 3.33\\
\cite{Distante2013} & Coherent & Homodyne window & 0.68 & 12-fold & $2.77$\footnotemark[1] & 1.39 & ---\\
\cite{Schaefermeier2018} & Squeezed, $430$ & Homodyne window & 0.97 & 22.2-fold & $4.2$ & 2.47 & ---\\
\cite{Wildfeuer2009} & Coherent, $3.9$, cavity & $k=7$ photons & 0.055 & $\sigma_{\rm cl}/\sigma_7=2.9$ & $19\times$ bound\footnotemark[2] & --- & ---\\
\end{tabular}
\end{ruledtabular}
\footnotetext[1]{Width of the ideal response. The photon number of the reported value is not given in the text of Ref.~\cite{Distante2013}.}
\footnotetext[2]{Calculated FWHM of the seven-photon peak relative to Corollary~\ref{cor:width}. The experiment reports standard deviations.}
\end{table*}

\textit{Parity and zero count with coherent light.} Cohen \textit{et al.}~\cite{Cohen2014} measured the parity and the zero-count probability with a photon-number-resolving detector. They report half widths at $1/e$ of the maximum as fractions of the wavelength, for detected mean photon numbers. A lossy coherent state is a coherent state, so the detected photon number is the appropriate $\FQ$. We convert to a FWHM with the factor $2\sqrt{\ln2}$ of a Gaussian peak. The zero-count fringes have $3.34(7)$ and $3.29(10)$. They sit at the optimum $3.33$ of Proposition~\ref{prop:optimal} within the errors. The parity fringe has $2.34(4)$, which is the ideal parity value $2.36$ and lies above the optimum $2.15$.

\textit{Homodyne windows.} Distante \textit{et al.}~\cite{Distante2013} and Sch\"afermeier \textit{et al.}~\cite{Schaefermeier2018} select the outcome $|p|\le a$ of a homodyne measurement, with $a=1/2$ in units in which the vacuum variance is $1/4$. For a coherent state this outcome has the peak height $P=\mathrm{erf}(\sqrt2a)=0.68$ and a FWHM of $2.77/\sqrt{\FQ}$. It is narrower than the optimal full-contrast fringe because it is a peak below full contrast. Corollary~\ref{cor:width} allows $1.39/\sqrt{\FQ}$ at this height. A 12-fold narrowing of the standard fringe corresponds to about $110$ photons for the ideal response. In Ref.~\cite{Schaefermeier2018} the coherent state has $427$ photons and is combined with a squeezed vacuum. From the measured squeezing of $6.5$~dB we estimate $\FQ\approx427/0.47^2\approx1.9\times10^3$. The reported narrowing of $22.2$ refers to the standard signal, for which we take a FWHM of $2\pi/3$. The fringe then has a FWHM of $0.094$~rad, or $4.2/\sqrt{\FQ}$, in agreement with $4.3/\sqrt{\FQ}$ from the response function of that work. The peak height is $0.97$, and Corollary~\ref{cor:width} gives $2.47/\sqrt{\FQ}$. The experiment is a factor $1.7$ above the bound.

\textit{Number-resolved cavity peaks.} In Ref.~\cite{Wildfeuer2009} a coherent state with $\bar n=3.9$ passes a cavity with a mirror reflectivity of $0.91$. The number-resolved peaks with $k\ge4$ are narrower than the classical transmission peak, by a calculated factor of $2.1$ in the FWHM for $k=7$. The experiment reports the standard deviation of the peaks, which improves by up to $2.9$. The peaks are $15$ to $33$ times wider than Corollary~\ref{cor:width} allows with the quantum Fisher information of the cavity output.

All experiments respect the limits. The coherent-state experiments with full-contrast outcomes operate at the optimum of Proposition~\ref{prop:optimal}. The squeezed-light experiment is within a factor of two of its bound.

\section{Discussion}\label{sec:discussion}

The results separate three roles of photon-number resolution.

For coherent light, number resolution cannot improve a full-contrast fringe. On--off detection already attains the optimum of Proposition~\ref{prop:optimal}. Number-resolved outcomes give peaks that are $30\%$ narrower, at a reduced height. Number resolution does not help the estimation of a phase either. The counts are Poissonian, so the total count is a sufficient statistic for the mean and carries all the Fisher information. Number-resolved fringes, such as the transmission peaks observed behind a Fabry--Perot interferometer~\cite{Wildfeuer2009}, are peaks below full contrast. They are narrower than the classical fringe because the classical fringe is the single-photon fringe, which lies a factor $\sqrt{\bar n}$ above the limit. They obey Corollary~\ref{cor:width} with the quantum Fisher information of the cavity output and stay far above it, by factors of 15 to 33 for the parameters of that experiment (Sec.~\ref{sec:experiments}). The band-limit bounds of Sec.~\ref{sec:rare} do not apply to a cavity, whose response contains all harmonics of the round-trip phase.

For nonclassical light, number resolution pays because it gives access to $\FQ$. Section~\ref{sec:squeezed} gives an explicit case. The parity of the photon number turns squeezing into a full-contrast fringe that is narrower by the factor $e^{r}$, whereas on--off detection gains at most a factor $\sqrt2$. Photon counting saturates the quantum Cram\'er--Rao bound of the squeezed-state interferometer~\cite{Pezze2008}, and a resolution of a few times the mean photon number retains most of this information~\cite{Liu2017}. Complete photon counting also raises the loss tolerance of a quantum advantage~\cite{Machado2026}. A larger accessible Fisher information allows a narrower fringe, up to the cap of Eq.~(\ref{eq:losscap}).

For the resolution of two phases, the decisive resource is a perfect null. A detector that distinguishes zero from one or more photons is sufficient.

The analysis has limitations. Proposition~\ref{prop:optimal} gives the optimal fringe for pure probes only. Theorem~\ref{thm:band} assumes a unitary phase encoding. Proposition~\ref{prop:tail} is derived for pure probes, and the bound for rare peaks is tight only up to a factor of about two. The loss cap is not known to be attainable. The comparison with experiments rests on the conversion of the reported widths made here. The two-phase analysis is local, in the sense of the Fisher information, and assumes that the mean phase $\varphi_0$ is known.

\section{Conclusions}

A detection fringe cannot be narrower than the quantum Fisher information of the probe allows. For a full-contrast fringe the limit is $\pi/\sqrt{\FQ}$. The narrowest full-contrast fringe of a pure probe is its fidelity fringe. N00N states reach the limit. Coherent light has a Gaussian fidelity fringe with the same curvature at the peak and a FWHM of $3.33/\sqrt{\FQ}$, and on--off detection produces this fringe. For squeezed light, the parity of the photon number is the measurement that turns the larger Fisher information into a narrower fringe. Rare peaks gain a logarithmic factor at most, and are never narrower than the Heisenberg scale $\pi/N$ for $N$ photons. Loss limits every probe to a constant factor. The same quantity, the curvature of a perfect fringe extremum, is the Fisher information for resolving two close phases. Super-resolution and super-sensitivity are therefore not independent properties. Both are bounded by the quantum Fisher information, and a narrow fringe is useful to the extent that it comes with a perfect null.

\begin{acknowledgments}
This research received no external funding. During the preparation of this manuscript, the author used Claude Fable 5.2 (Anthropic) for literature search, for the derivation of the bounds, for numerical simulations and for drafting. The author takes full responsibility for the content of this publication.
\end{acknowledgments}

\section*{Data availability}

The Python script that generates all figures and numerical values of this article, together with random tests of Lemma~\ref{lem:fringe}, Corollary~\ref{cor:signal}, Proposition~\ref{prop:optimal} and Theorem~\ref{thm:band} and a Fock-space test of Eqs.~(\ref{eq:sqparity})--(\ref{eq:sqloss}), is available from the author on request.

\appendix

\section{Derivations}\label{app:derivations}

\subsection{Coherent probe: fidelity and widths}

Behind the first beam splitter the two arms hold coherent states with amplitude $\alpha/\sqrt2$. The phase shift multiplies the amplitudes by $e^{\mp i\varphi/2}$. With $|\langle\beta|\beta e^{i\theta}\rangle|^2=\exp[-4|\beta|^2\sin^2(\theta/2)]$ for each arm, the fidelity is Eq.~(\ref{eq:cohfid}). The half-maximum points of Eqs.~(\ref{eq:onoff}) and~(\ref{eq:cohfid}) give the widths $4\arcsin x$ and $8\arcsin(x/2)$ with $x=\sqrt{\ln2/\bar n}$. Their ratio is $1+x^2/8+O(x^4)$.

For the outcome ``exactly $k$ photons'', the half-maximum condition is $k\ln(\mu/k)-(\mu-k)=-\ln2$. Its two solutions $\mu_\pm$ give the phases $\varphi_\pm=2\arcsin\sqrt{\mu_\pm/\bar n}$. For $k\ll\bar n$ the width is $2(\sqrt{\mu_+}-\sqrt{\mu_-})/\sqrt{\bar n}$. For large $k$ the variable $\sqrt\mu$ is Gaussian with variance $1/4$, which gives $2\sqrt{2\ln2}/\sqrt{\bar n}$.

\subsection{Scaling law for rare peaks}

Let the generator distribution be Gaussian with standard deviation $\sigma=\sqrt{\FQ}/2$. A window of $\pm m\sigma$ has $\Omega_W=m\sqrt{\FQ}$ and a weight $\delta=\mathrm{erfc}(m/\sqrt2)\le e^{-m^2/2}$ outside. Choose $m$ such that $e^{-m^2/2}=\gamma P$ with a fixed $\gamma<\gamma_0=[(1-1/\sqrt2)/2]^2=0.021$. The bracket of Eq.~(\ref{eq:tail}) is then at least
\begin{equation}
b(\gamma)=\arcsin\frac{1-\sqrt\gamma}{1+\sqrt\gamma}-\arcsin\frac{1/\sqrt2+\sqrt\gamma}{1+\sqrt\gamma},
\end{equation}
which does not depend on $P$, and Proposition~\ref{prop:tail} gives
\begin{equation}
\mathrm{FWHM}\times\sqrt{\FQ}\ge\frac{4\,b(\gamma)}{\sqrt{2\ln(1/P)+2\ln(1/\gamma)}} .
\end{equation}
For $P\to0$ at fixed $\gamma$ the right-hand side tends to $4b(\gamma)/\sqrt{2\ln(1/P)}$. Since $b(\gamma)\to\pi/4$ for $\gamma\to0$, the optimised bound obeys Eq.~(\ref{eq:log}). The constant of the main text is $c=2\ln(1/\gamma_0)=7.7$. For a Poissonian probe the Gaussian form of the tails requires $m\sigma\ll\bar n$, that is, $\ln(1/P)\ll\bar n$.

For the two-component outcome, the amplitudes at $\bar n\pm h$ are $\psi\approx(2\pi\bar n)^{-1/4}e^{-h^2/(4\bar n)}$, and the peak height is $P=2\psi^2$. Solving for $h$ and inserting $\mathrm{FWHM}=\pi/(2h)$ and $\FQ=4\bar n$ gives Eq.~(\ref{eq:twocomp}).

\subsection{Squeezed probe}

The interferometer acts on the two input modes as a rotation. The dark output mode is $\hat b_{\rm out}=\cos(\varphi/2)\,\hat b+\sin(\varphi/2)\,\hat a$, where $\hat a$ carries the coherent state and $\hat b$ the squeezed vacuum. Its state is Gaussian with the mean $d=(\sqrt{2\bar n_cS},0)$ in the quadratures $(x,p)$ and the covariance matrix $\sigma=\tfrac12\,\mathrm{diag}(Ce^{-2r}+S,\,Ce^{2r}+S)$, where the vacuum has $\sigma=\tfrac12$. The parity is $\pi$ times the Wigner function at the origin, $s=\exp(-\tfrac12d^T\sigma^{-1}d)/(2\sqrt{\det\sigma})$, which is Eq.~(\ref{eq:sqparity}). The zero-count probability is $\exp[-\tfrac12d^T(\sigma+\tfrac12)^{-1}d]/\sqrt{\det(\sigma+\tfrac12)}$, which is Eq.~(\ref{eq:sqzero}). Loss replaces $\sigma$ by $\eta\sigma+(1-\eta)/2$ and $d$ by $\sqrt\eta\,d$, which gives Eq.~(\ref{eq:sqloss}). For $\bar n_c\gg\sinh^2r$ the quantum Fisher information of the output is dominated by the displacement term $(\partial_\varphi d)^T\sigma^{-1}(\partial_\varphi d)$ at $\varphi=0$, which is Eq.~(\ref{eq:sqfqloss}). Equations~(\ref{eq:sqfq}) and (\ref{eq:sqparity})--(\ref{eq:sqloss}) were checked against a simulation in the Fock basis. The deviations were below $10^{-9}$.

\subsection{Two-phase resolution}

A Poissonian count with mean $\mu(\varepsilon)$ carries the Fisher information $(\partial_\varepsilon\mu)^2/\mu$. With $\mu=\bar n\sin^2(\varepsilon/4)$ this is Eq.~(\ref{eq:darkport}). With $\mu=V\bar n\sin^2(\varepsilon/4)+b$ and small $\varepsilon$ it is Eq.~(\ref{eq:crossover}). For two simultaneous lines, the sum over both ports with the means $(\bar n/2)[1\pm\cos\varphi_0\cos(\varepsilon/2)]$ is Eq.~(\ref{eq:twolines}).

For a phase that jumps at mid-fringe, the difference of the two counts has the mean $\pm m$ with $m\simeq\bar n\varepsilon/2$ and the variance $\bar n$. An equal mixture of two Gaussians with the means $\pm m$ and the variance $\sigma^2$ has the density $g(x)[1+m^2(x^2-\sigma^2)/(2\sigma^4)]$ to second order in $m$, where $g$ is the centred Gaussian. Its Fisher information for $m$ is $2m^2/\sigma^4$. With $\sigma^2=\bar n$ this gives $I_\varepsilon=\bar n^2\varepsilon^2/8$.

\subsection{Fabry--Perot interferometer}

A lossless cavity with mirror reflectivity $R$ has the amplitudes $t_{\rm c}=(1-R)e^{i\theta}/(1-Re^{2i\theta})$ and $r_{\rm c}=\sqrt R\,(1-e^{2i\theta})/(1-Re^{2i\theta})$ for transmission and reflection, with $|t_{\rm c}|^2=\tau=1/(1+\fin\sin^2\theta)$ and $\fin=4R/(1-R)^2$. For two lines at $\theta=\pm\varepsilon/2$ the reflected count has the mean $\bar n(1-\tau)\simeq\bar n\fin\varepsilon^2/4$, and the transmitted count has $\bar n\tau$. The rule of the preceding subsection gives $\bar n\fin$ and $\bar n\fin^2\varepsilon^2/4$.

A single photon leaves the cavity in the state $t_{\rm c}|1,0\rangle+r_{\rm c}|0,1\rangle$. At resonance, $t_{\rm c}'=i(1+R)/(1-R)$ and $r_{\rm c}'=-2i\sqrt R/(1-R)$. Without a phase reference the quantum Fisher information is $4(|t_{\rm c}'|^2+|r_{\rm c}'|^2-|t_{\rm c}^*t_{\rm c}'|^2)=4\fin$. With a reference it is $4(|t_{\rm c}'|^2+|r_{\rm c}'|^2)=8\fin+4$. Coherent light multiplies both values by $\bar n$.

For the number-resolved peaks $p_k=e^{-\bar n\tau}(\bar n\tau)^k/k!$ the FWHM was computed numerically and compared with Corollary~\ref{cor:width}, using the largest value of $4\bar n(|t_{\rm c}'|^2+|r_{\rm c}'|^2)$ over the peak. For $\bar n=3.9$ and $R=0.91$ the ratio of the two lies between $15$ and $33$ for $k=1,\dots,7$.

\end{document}